\documentclass[10pt,a4paper]{article}
\usepackage{xurl}
\usepackage{singlecolumn}
\usepackage{amsthm,mathtools}

\numberwithin{equation}{section}

\theoremstyle{definition}
\newtheorem{theorem}{Theorem}[section]
\newtheorem{lemma}[theorem]{Lemma}
\newtheorem{proposition}[theorem]{Proposition}

\theoremstyle{remark}
\newtheorem{remark}[theorem]{Remark}

\newcommand{\R}{\mathbb{R}}
\newcommand{\C}{\mathbb{C}}
\newcommand{\ii}{\mathrm{i}}
\newcommand{\Ree}{\operatorname{Re}}
\newcommand{\boxA}{\mathcal{A}}
\newcommand{\hull}{\mathcal{H}}

\title{\vspace{-1.2em}\bfseries Robust Strictly Positive Real Synthesis for\\Seventh-Order Interval Polynomial Families\vspace{-0.4em}}
\author{\normalsize Tiancheng Xu\textsuperscript{1}\quad Guowei Dou\textsuperscript{1}\quad Xiang Ji\textsuperscript{1}\quad ZhengTai Xiong\textsuperscript{1}\quad Long Wang\textsuperscript{2,3}\quad Wensheng Yu\textsuperscript{1}}
\date{\vspace{-1.2em}}
\renewcommand{\runningtitle}{Robust SPR Synthesis for Seventh-Order Interval Polynomials}
\renewcommand{\reporttype}{}
\hypersetup{
  pdftitle={Robust Strictly Positive Real Synthesis for Seventh-Order Interval Polynomial Families},
  pdfauthor={Tiancheng Xu, Guowei Dou, Xiang Ji, ZhengTai Xiong, Long Wang, and Wensheng Yu}
}

\begin{document}
\maketitle
\footnotetext[1]{School of Electronic Engineering, Beijing University of Posts and Telecommunications, Beijing 100876, China.}
\footnotetext[2]{Center for Systems and Control, College of Engineering, Peking University, Beijing 100871, China.}
\footnotetext[3]{Center for Multi-Agent Research, Institute for Artificial Intelligence, Peking University, Beijing 100871, China.}

\begin{abstract}
We prove that every monic seventh-order Hurwitz-stable real interval polynomial family (allowing arbitrary degenerate coefficient intervals) admits a single real common strictly positive real (SPR) numerator of exact degree $7$. The proof reformulates existence as origin separation of a compact convex hull of normalized evaluation rows, and excludes any hypothetical minimal-width first-loss counterexample via contact phase-word classification and elimination of the two surviving single-endpoint configurations. The theorem has been completely formally verified in the interactive theorem prover Lean~4.
\end{abstract}

\section{Introduction}\label{sec:intro}

Strictly positive real (SPR) transfer functions are fundamental in passivity analysis, absolute stability, adaptive control, and output-error system identification~\cite{DasguptaBhagwat1987,YuWang2008}. For a real interval polynomial family $\boxA$, Kharitonov's theorem~\cite{Kharitonov1978} reduces robust Hurwitz stability to four vertex polynomials, and for any \emph{fixed} numerator $b(s)$, checking $\Ree[b(\ii\omega)/a(\ii\omega)] > 0$ across $\boxA$ likewise reduces to these four vertices~\cite{AndersonEtAl1990,WangYu2001}. Robust SPR \emph{synthesis}, however, asks whether a \emph{single} fixed real numerator $b(s)$ of the same degree exists for every Hurwitz-stable interval box $\boxA$.

Existence of a common equal-degree SPR numerator was established for low-order interval families ($n \le 4$) in~\cite{AndersonEtAl1990,BetserZeheb1993,YuWangFourth2001,WangYu2001}, and for arbitrary-order Hurwitz-stable polynomial segments in~\cite{YuWangAckermann2004}. Subsequent work extended the interval-box existence theorem to orders five and six, while counterexamples are known for all orders $n \ge 10$. Whether robust Hurwitz stability suffices at order seven has remained open.

In this paper we settle the seventh-order case affirmatively (Theorem~\ref{thm:main}). Instead of constructing an explicit numerator by hand for every box, we use convex duality on compactified frequency evaluation rows to reduce the problem to excluding any minimal-width first-loss counterexample. Contact-word classification eliminates double-endpoint, all-interior, and six of eight single-endpoint layouts, leaving only two seven-contact single-endpoint configurations (at $t = 0$ and $t = \infty$), which are then ruled out by cubic odd-width derivative bounds, width-minimality perturbations, and Cayley-coordinate residual estimates. Every step of the proof, including the finite phase-word sieve and Bernstein polynomial certificates, has been formally verified in Lean~4.

\section{Problem Formulation, Convex Duality, and Fixed-Axis Synthesis}\label{sec:problem}

Consider a monic seventh-order real interval polynomial box
\begin{equation}\label{eq:box}
  \boxA = \left\{ a(s) = s^7 + \sum_{j=0}^{6} a_j s^j : \ell_j \le a_j \le u_j \quad (0 \le j \le 6) \right\},
\end{equation}
where $\ell_j, u_j \in \R$ satisfy $\ell_j \le u_j$ (arbitrary degeneracies $\ell_j = u_j$ are permitted). We say $\boxA$ is \emph{Hurwitz} (or strictly Hurwitz stable) if every $a \in \boxA$ has all its complex roots in the open left half-plane $\{s \in \C : \Ree s < 0\}$.

\begin{theorem}[Seventh-order robust SPR synthesis]\label{thm:main}
Let $\boxA$ be a Hurwitz box of the form~\eqref{eq:box}. Then there exists a real polynomial $b(s) = \sum_{j=0}^{7} b_j s^j$ with $b_0 > 0$ and $b_7 > 0$ (hence of exact degree $7$) such that
\begin{equation}\label{eq:target}
  \Ree\frac{b(\ii\omega)}{a(\ii\omega)} > 0
  \qquad (\forall\,a \in \boxA,\ \forall\,\omega \in \R).
\end{equation}
\end{theorem}

Setting $t = \omega^2 \ge 0$, decompose any $a \in \boxA$ and candidate $b(s) = \sum_{j=0}^7 b_j s^j$ into even and odd parts along the imaginary axis:
\begin{equation}\label{eq:parity}
  \begin{aligned}
    a(\ii\omega) &= F_a(t) + \ii\omega H_a(t), &
    F_a(t) &= a_0 - a_2 t + a_4 t^2 - a_6 t^3, &
    H_a(t) &= a_1 - a_3 t + a_5 t^2 - t^3, \\
    b(\ii\omega) &= B(t) + \ii\omega G(t), &
    B(t) &= b_0 - b_2 t + b_4 t^2 - b_6 t^3, &
    G(t) &= b_1 - b_3 t + b_5 t^2 - b_7 t^3.
  \end{aligned}
\end{equation}
Define the real frequency pairing polynomial
\begin{equation}\label{eq:pairing}
  \Phi_a(b; t) \coloneqq F_a(t) B(t) + t\,H_a(t) G(t) = |a(\ii\omega)|^2 \Ree\frac{b(\ii\omega)}{a(\ii\omega)}.
\end{equation}
For fixed $t \ge 0$, as $a$ ranges over $\boxA$, the pair $(F_a(t), H_a(t))$ sweeps a closed axis-aligned rectangle whose four corners are realized by four Kharitonov vertices of $\boxA$ independent of $t$~\cite{AndersonEtAl1990,WangYu2001,YuWang2008}, and whose even and odd side widths are
\begin{equation}\label{eq:widths}
  W(t) = \sum_{j=0}^{3} (u_{2j} - \ell_{2j})\,t^j, \qquad
  V(t) = \sum_{j=0}^{2} (u_{2j+1} - \ell_{2j+1})\,t^j.
\end{equation}
Note that because $\boxA$ is monic ($a_7 \equiv 1$), $\deg W \le 3$ and $\deg V \le 2$, with all coefficients of $W$ and $V$ nonnegative.

For $t \in [0, \infty]$, let $r_a(t) \in \R^8$ be the coefficient row of the linear functional $b \mapsto \Phi_a(b; t)/(1+t)^7$, continuously extended to $t = \infty$ via the compactified coordinate $t/(1+t) \in [0,1]$. Its endpoints are $r_a(0) = a_0 e_0$ (with $a_0 > 0$ by Hurwitz stability) and $r_a(\infty) = e_7$, where $e_0, \ldots, e_7$ is the standard basis of $\R^8$. Let $\hull(\boxA) \subset \R^8$ denote the compact convex hull of $\{r_a(t) : a \in \boxA,\ t \in [0, \infty]\}$.

\begin{lemma}[Origin separation equivalence]\label{lem:hull}
A Hurwitz box $\boxA$ admits a real polynomial $b(s) = \sum_{j=0}^7 b_j s^j$ with $b_0, b_7 > 0$ satisfying~\eqref{eq:target} if and only if $0 \notin \hull(\boxA)$.
\end{lemma}

\begin{proof}
If $b$ satisfies~\eqref{eq:target} with $b_0, b_7 > 0$, then identifying $b$ with $\beta = (b_0, \ldots, b_7) \in \R^8$ gives $\langle r_a(t), \beta\rangle > 0$ for all $a \in \boxA$ and $t \in [0, \infty]$ (at $t=0$ this is $a_0 b_0 > 0$, at $t=\infty$ it is $b_7 > 0$). By compactness of $\boxA \times [0,\infty]$, $\langle r, \beta\rangle$ has a strictly positive minimum on $\hull(\boxA)$, so $0 \notin \hull(\boxA)$.

Conversely, if $0 \notin \hull(\boxA)$, let $p \in \hull(\boxA)$ be the unique point minimizing $\|x\|_2$ over $\hull(\boxA)$. For every $r \in \hull(\boxA)$, differentiating $\|p + \theta(r - p)\|_2^2$ at $\theta = 0^+$ gives
\begin{equation}\label{eq:proj}
  \langle r, p\rangle \ge \|p\|_2^2 > 0.
\end{equation}
Taking $p = (b_0, \ldots, b_7)$ as the coefficients of $b(s)$ yields $b_7 = \langle e_7, p\rangle > 0$, $a_0 b_0 = \langle a_0 e_0, p\rangle > 0$ (hence $b_0 > 0$), and $\Phi_a(b; t) > 0$ for all $a \in \boxA$ and $t \ge 0$. Dividing by $|a(\ii\omega)|^2 > 0$ and using conjugate symmetry gives~\eqref{eq:target}.
\end{proof}

\begin{lemma}[Fixed-axis synthesis]\label{lem:fixed-axis}
If $W \equiv 0$ or $V \equiv 0$, then Theorem~\ref{thm:main} holds for $\boxA$.
\end{lemma}

\begin{proof}
Pick any member $a_* \in \boxA$ with blocks $F = F_{a_*}$ and $H = H_{a_*}$.
If $V \equiv 0$ (fixed odd axis $H_a \equiv H$), set $G = H$ and $B = \varepsilon F$ for $\varepsilon > 0$. By Hermite--Biehler strict interlacing~\cite{Holtz2003}, at $t = 0$ and at each of the three positive roots of $H$, $F_a(t)F(t) > 0$ uniformly over $\boxA$, while $t H(t)^2 > 0$ on $(0, \infty)$ away from the roots of $H$, and $b_7 = 1 > 0$. Continuity on compact neighborhoods of the roots of $H$ and compactness of the remaining finite set give $\Phi_a(b; t) > 0$ for sufficiently small $\varepsilon > 0$.

If $W \equiv 0$ (fixed even axis $F_a \equiv F$), set $B = F$ and $G = \varepsilon H$ for $\varepsilon > 0$. At the three positive roots of $F$, strict interlacing gives $t H_a(t) H(t) > 0$ uniformly over $\boxA$, and for sufficiently large $t$, $H_a(t)H(t) > 0$ since every $H_a$ has leading term $-t^3$. Choosing $\varepsilon > 0$ small enough preserves positivity on the remaining compact frequency set, while $b_0 = a_{*,0} > 0$ and $b_7 = \varepsilon > 0$.
\end{proof}

\section{Minimal-Width First-Loss Representative and Contact Reduction}\label{sec:first-loss}

Suppose for contradiction that Theorem~\ref{thm:main} fails. Over all Hurwitz boxes $\boxA$ with $0 \in \hull(\boxA)$, minimize the finite-valued lexicographic width score
\begin{equation}\label{eq:score}
  \sigma(\boxA) \coloneqq \bigl(\mathbf{1}_{[t]V > 0},\ \mathbf{1}_{W(0) > 0} + \mathbf{1}_{[t^2]W > 0}\bigr) \in \{0,1\} \times \{0,1,2\},
\end{equation}
where $[t^k]P$ denotes the coefficient of $t^k$ in $P$. By Lemma~\ref{lem:fixed-axis}, any failed box has $W \not\equiv 0$ and $V \not\equiv 0$, so $W(t), V(t) > 0$ for all $t > 0$.

\begin{proposition}[First-loss representative and canonical contact certificate]\label{prop:first-loss}
Let $\boxA$ be a failed Hurwitz box minimizing~\eqref{eq:score}. Contracting $\boxA$ linearly toward its coefficient midpoint $c$ yields a first-loss Hurwitz subbox $\boxA_*$ with the same width score $\sigma(\boxA_*) = \sigma(\boxA)$ that simultaneously admits:
\begin{enumerate}[label=(\roman*)]
  \item a nonzero real weak common numerator $b_*(s)$ of degree $6$ or $7$ with positive leading coefficient, satisfying $\Phi_a(b_*; t) \ge 0$ for all $a \in \boxA_*$ and $t \ge 0$, whose roots lie in $\{s : \Ree s < 0\}$ except for at most one simple root at $s = 0$; and
  \item a positive-weight representation of $0 \in \hull(\boxA_*)$ by at most $8$ actual vertex--frequency rows in the supporting contact hyperplane $\{r : \langle r, b_*\rangle = 0\}$.
\end{enumerate}
\end{proposition}

\begin{proof}
For $r \in [0, 1]$, let $\boxA(r)$ be the box with midpoint $c$ and half-widths scaled by $r$. Every $\boxA(r)$ is a Hurwitz subbox of $\boxA$. At $r = 0$, $b = c$ is a strict common numerator, and by compactness the set $\{r \in [0,1] : 0 \notin \hull(\boxA(r))\}$ is open in $[0,1]$. Let $r_* \in (0, 1]$ be its infimum of failure, so $\boxA_* = \boxA(r_*)$ fails while $\boxA(r)$ succeeds for all $r < r_*$. Scaling all widths by $r_* > 0$ preserves every zero/nonzero pattern of coefficients, hence $\sigma(\boxA_*) = \sigma(\boxA)$.

Taking a convergent subsequence of unit-norm strict numerators for $\boxA(r_k)$ as $r_k \uparrow r_*$ yields a nonzero weak numerator $b_*$ for $\boxA_*$. In particular, $b_*$ cannot vanish at any nonzero imaginary-axis point $\ii\omega_0$ ($\omega_0 > 0$): for every $a \in \boxA_*$, $b_*/a$ is positive real on the closed right half-plane, so its derivative at the boundary zero $\ii\omega_0$ must be a positive real number; hence $b_*'(\ii\omega_0)/a(\ii\omega_0) > 0$, forcing all $a(\ii\omega_0)$ ($a \in \boxA_*$) to lie on a single ray from the origin. Yet both axis widths $W(\omega_0^2)$ and $V(\omega_0^2)$ are strictly positive, so $\{a(\ii\omega_0) : a \in \boxA_*\}$ fills a closed rectangle with nonempty interior, a contradiction. Thus $b_*$ has degree $6$ or $7$, positive leading coefficient, and all roots in the open left half-plane except possibly a simple root at $0$. Since $0 \in \hull(\boxA_*)$ lies on the supporting hyperplane $\{r : \langle r, b_*\rangle = 0\}$ of dimension $7$, Carath\'eodory's theorem represents $0$ as a strictly positive linear combination of at most $8$ extreme rows $r_{a_i}(t_i)$ of $\hull(\boxA_*)$ with $\langle r_{a_i}(t_i), b_*\rangle = 0$.
\end{proof}

At every positive contact frequency $t_i > 0$ of the certificate in Proposition~\ref{prop:first-loss}, both parity blocks $B_*(t_i)$ and $G_*(t_i)$ of $b_*$ are nonzero, the minimizing vertex $a_i \in \boxA_*$ is unique, and the pairing $\Phi_{a_i}(b_*; t)$ vanishes to order at least $2$ at $t_i$. Recording for each positive contact the number of positive roots of $B_*$ and $G_*$ lying strictly below $t_i$ assigns a finite \emph{contact phase word} to the canonical certificate.

\begin{proposition}[Reduction to two single-endpoint layouts]\label{prop:classification}
For any minimal-width first-loss box $\boxA_*$ from Proposition~\ref{prop:first-loss}, the canonical contact certificate cannot use both physical endpoints ($t = 0$ and $t = \infty$), nor can it consist solely of $8$ finite positive frequencies. Every surviving certificate has exactly $7$ strictly ordered finite positive contacts $0 < t_1 < \cdots < t_7$ and one physical endpoint $j \in \{0, 7\}$, so that for every $\beta = (b_0, \ldots, b_7) \in \R^8$,
\begin{equation}\label{eq:seven-rows}
  \sum_{i=1}^{7} \nu_i\,\Phi_{a_i}(\beta; t_i) = -m\,\beta_j,
  \qquad \nu_i > 0,\ m > 0,\ j \in \{0, 7\},
\end{equation}
and its contact phase word is either $1223455$ (when $j = 0$, the zero-end layout) or $1123445$ (when $j = 7$, the infinity-end layout).
\end{proposition}

\begin{proof}[Outline of classification (verified in Lean~4)]
The classification proceeds in four stages (formalized in \path{Lean/SPR/N7/}):
\begin{enumerate}[label=(\arabic*)]
  \item \emph{Double-endpoint exclusion.} If both $t = 0$ and $t = \infty$ appear, $b_*$ has degree $6$ with $b_*(0) = 0$, leaving $6$ finite positive contacts across $5$ root intervals. Cell-capacity counts restrict the word to two patterns, both eliminated by reversing the odd-endpoint corner spectra into reciprocal five-point layouts.
  \item \emph{Finite phase-word sieve.} Counting strict sign variations of seven corner-comparison polynomials against their degree budgets narrows the $59$ candidate words ($39$ positive-first-height interior, $4$ negative-first-height interior, and $8$ each for zero-end and infinity-end) to $10$ interior words and $10$ single-endpoint words ($5$ zero-end and $5$ infinity-end).
  \item \emph{All-interior and balanced single-endpoint exclusion.} All $10$ interior words and $2$ balanced single-endpoint words are ruled out by corner-spectrum factorizations and odd-width monotonicity (illustrated explicitly for the last interior word $01123446$ in Remark~\ref{rem:word-demo} below).
  \item \emph{Single-pole reduction of six remaining single-endpoint layouts.} Among the $8$ remaining single-endpoint words, six share a common five-lower-row single-pole chart whose affine deformation reaches either a pure-cubic definite midpoint or a real double-root width face ($W(0) = 0$ or $[t^2]W = 0$). All three terminal regions are excluded by exact dyadic Bernstein polynomial certificates (\path{MidpointDyadicResult}, \path{ZeroWidthPackedVerified}, \path{InfinitePackedVerified}).
\end{enumerate}
Only the two last words $1223455$ ($j = 0$) and $1123445$ ($j = 7$) remain.
\end{proof}

\begin{remark}[Worked elimination of the interior word $01123446$]\label{rem:word-demo}
To illustrate how a phase word encodes an explicit contradiction, consider the last surviving interior word $01123446$. Let $Q_0 = -B_*$ (roots $v_1 < v < \rho$) and $P_0 = -G_*$ (roots $p < q < \tau$), and let $H_-(t) = (A - t)(U - t)(C - t)$ be the lower-odd boundary polynomial. The word specifies three contacts $a < f < s$ on the lower-even/lower-odd corner $S_0 = t P_0 H_- - Q_0 F_-$, two contacts $b < c$ on the upper-even/lower-odd corner $S_1 = t P_0 H_- - Q_0 F_+$, and a tail contact $z > \tau$ on the upper-even/upper-odd corner $S_3 = S_1 + t P_0 V$, ordered as
\[
  0 < a < v_1 < b < A < c < p < v < q < f < U < s < \rho < \tau < z, \qquad C > \rho.
\]
Hence $S_0(t) = (t + \beta)(t - a)^2(t - f)^2(t - s)^2$ and $S_1(t) = (t + \gamma)(t - b)^2(t - c)^2 |t - \zeta|^2$ with $\beta, \gamma > 0$. In the projective coordinate $\chi(t) \coloneqq (t - v_1)/(t - v)$, set $B = -\chi(b)$, $D = -\chi(c)$, $P = -\chi(p)$, $Q = \chi(q)$, $T = \chi(\tau)$, $k = \chi(0)$, and $g = \chi(-\gamma)$, so that $0 < B < D < P$ and $0 < k < g < 1 < T < Q$. Comparing $\sqrt{S_0 S_1} = t P_0 H_-$ at $v_1$ and $v$ yields the exact modulus bound
\[
  M \coloneqq |\chi(\zeta)|
  = \frac{k}{\chi(a)\sqrt{\chi(-\beta)\chi(-\gamma)}}
    \frac{P}{D}\frac{Q}{\chi(f)}\frac{|\chi(A)|}{B}\frac{\chi(U)}{\chi(s)}\,\chi(C)\,T
  > \frac{T P}{D} \eqqcolon M_0
\]
(which also rules out two negative real residual roots, as they would give $\sqrt{\chi(r_1)\chi(r_2)} < 1$ on the left).

On $(p, v) \cup (\tau, \infty)$, we have $P_0 < 0$ and $R(t) \coloneqq S_1(t)/(-t^3 P_0(t)) > 0$. For the tail contact $z > \tau$, set $Z = \chi(z) \in (1, T)$ and define the reflected midpoint $d \in (p, v)$ uniquely by $\chi(d) = -X$, where $X \coloneqq TP/Z > P$. Writing $R(t)/R(v)$ in the coordinate $x = \chi(t)$ and bounding the elementary projective ratios gives
\[
  \frac{R(d)}{R(z)}
  < \frac{(X - D)^2}{X - P}(T - Z)\left(\frac{X + M}{M - Z}\right)^{\!2}
    \frac{Z(Z + P)}{(Z + D)^2 X(X + T)}.
\]
The right-hand side decreases strictly in $M > Z$; substituting the smaller value $M_0 = TP/D$ reduces it identically to $1$ via $X - D = D(M_0 - Z)/Z$, $X + M_0 = M_0(D + Z)/Z$, $X - P = P(T - Z)/Z$, and $X + T = T(P + Z)/Z$. Thus $R(d) < R(z)$. Since $S_3(d) \ge 0$, $S_3(z) = 0$, and $P_0(d), P_0(z) < 0$, we obtain
\[
  \frac{V(d)}{d^2} \le R(d) < R(z) = \frac{V(z)}{z^2} \qquad (0 < d < z).
\]
However, $V(t)/t^2 = v_0/t^2 + v_1/t + v_2$ with $v_0, v_1, v_2 \ge 0$ is nonincreasing on $(0, \infty)$, a contradiction.
\end{remark}

\section{Exclusion of the Two Single-Endpoint Configurations}\label{sec:endpoints}

We now rule out the two remaining layouts in Proposition~\ref{prop:classification} and complete the proof of Theorem~\ref{thm:main}.

\subsection{Zero-End Configuration (\texorpdfstring{$j = 0$}{j = 0}, Word \texorpdfstring{$1223455$}{1223455})}\label{subsec:zero-end}

Apply the reciprocal transformation $a^\#(s) = s^7 a(1/s)$ to every $a \in \boxA_*$ and $\beta^\#(s) = s^7 \beta(1/s)$ to test numerators. Each reciprocal member has constant term $1$, leading coefficient $a_0 \in [\ell_0, u_0] \subset (0, \infty)$, independent coefficient intervals, and strict Hurwitz stability. At $x = 1/t > 0$,
\begin{equation}\label{eq:reciprocal}
  \Phi_{a^\#}(\beta^\#; x) = x^7 \Phi_a(\beta; 1/x), \qquad
  W^\#(x) = x^3 V(1/x), \qquad
  V^\#(x) = x^3 W(1/x).
\end{equation}
Setting $\nu_i^\# = t_i^7 \nu_i > 0$ and reversing the order of the seven frequencies converts~\eqref{eq:seven-rows} with $j = 0$ into an infinity-end layout ($1123445$) with zero constant even width $W^\#(0) = 0$ and a nonnegative-coefficient cubic odd width $V^\#$ of degree at most $3$.

In the working frequency coordinates (with physical origin $o$, five lower contacts $s < a < d < e < f$, two upper odd contacts $a < b < c < d$, and middle reference even root $y \in (b, c)$), write $q(t) = (t - p)(r - t)$ for the two-atom quadratic, $j_t \coloneqq (t - o)(V^\#)'(t - o)/V^\#(t - o)$ for the logarithmic derivative of $V^\#$ multiplied by physical frequency, and $M_b, M_c$ for the early and late upper-contact tangent margins. The seven-row certificate~\eqref{eq:seven-rows} requires
\begin{equation}\label{eq:two-contact}
  q(b) M_b + q(c) M_c < 0,
\end{equation}
while the five-lower-row budgets on a zero-constant even-width chart satisfy
\begin{equation}\label{eq:margins}
  (c - o) M_c > \tfrac{1}{2}(2 - j_c), \qquad
  M_b > \frac{y - b}{(b - a)(b - s)} + \frac{1}{f - b} + \frac{1 + j_b}{2(b - o)}.
\end{equation}

\begin{lemma}[Cubic odd-width derivative inequality]\label{lem:cubic-width}
For every nonzero cubic polynomial $V^\#(\tau) = \sum_{k=0}^3 v_k \tau^k$ with $v_k \ge 0$ and every $\rho = (c - o)/(b - o) \ge 1$,
\begin{equation}\label{eq:cubic-ineq}
  \rho\,(1 + j_b) \ge 4\,(j_c - 2).
\end{equation}
\end{lemma}

\begin{proof}
If $j_c \le 2$, the right-hand side is nonpositive while $\rho(1 + j_b) > 0$. Assume $m \coloneqq j_c > 2$. Writing $p_k \propto v_k (b - o)^k$ for the monomial weights at $b - o$, replacing the $k=1,2$ weights by zero-degree and cubic weights with the same mean $j_b$ strictly increases $j_c$: for $k \in \{1, 2\}$, the inequality $(k - m)\rho^k \le -(1 - k/3)m + (k/3)(3 - m)\rho^3$ holds with equality at $\rho = 1$ and nonnegative derivative on $\rho \ge 1$. Thus it suffices to check $V^\#(\tau) = 1 + P(\tau/(b-o))^3$ with $P \ge 0$. Clearing positive denominators reduces~\eqref{eq:cubic-ineq} to
\[
  (\rho + 8) + P\bigl(4\rho + \rho^4 - 4\rho^3 + 8\bigr) + 4 P^2 \rho^3 (\rho - 1) \ge 0.
\]
Setting $x = \rho - 1 \ge 0$, the coefficient of $P$ is $9 - 4x - 6x^2 + x^4 > 0$ for $0 \le x \le 1/2$. For $x \ge 1/2$, since $\min_{\rho \ge 1}\rho^3(\rho - 4) = -27$, the coefficient of $P$ is at least $-13$, while $16(\rho + 8)\rho^3(\rho - 1) > 13^2$, so the quadratic in $P$ is strictly positive by AM--GM.
\end{proof}

\begin{proposition}[Exclusion of the zero-end configuration]\label{prop:zero-end}
No minimal-width first-loss box $\boxA_*$ can realize~\eqref{eq:seven-rows} with $j = 0$ and word $1223455$.
\end{proposition}

\begin{proof}[Proof outline]
Whenever $q(c) \le 4 q(b)$, combining~\eqref{eq:margins} with Lemma~\ref{lem:cubic-width} gives $q(b)M_b + q(c)M_c > \frac{q(b)}{2(b-o)}(1 + j_b) + \frac{q(c)}{2(c-o)}(2 - j_c) \ge 0$, contradicting~\eqref{eq:two-contact}. Hence any surviving configuration must satisfy $j_c > 2$ and $q(c) > 4 q(b)$, which together with~\eqref{eq:two-contact} and~\eqref{eq:margins} forces the geometric bounds
\[
  r - c < \frac{d - c}{2}, \qquad 2(y - b) < c - b.
\]
Retaining the positive cross-term from the seven-row quadrature further forces the five lower contacts to satisfy $f - d < (\sqrt{2} - 1)(d - y)$. Substituting these bounds back into the early--late tangent comparison reduces the contradiction to the strict positivity of two three-variable polynomials on a closed cube, verified via exact Bernstein control nets (\path{ZeroEndComplement}, \path{ZeroEndPackedPricePos}, \path{LastWordZeroConstantExclusions}).
\end{proof}

\subsection{Infinity-End Configuration (\texorpdfstring{$j = 7$}{j = 7}, Word \texorpdfstring{$1123445$}{1123445})}\label{subsec:direct-end}

\begin{lemma}[Width-minimality face reduction]\label{lem:width-face}
On a minimal-width first-loss box $\boxA_*$ realizing~\eqref{eq:seven-rows} with $j = 7$ and word $1123445$, we have
\begin{equation}\label{eq:w0-w2}
  W(0)\cdot [t^2]W = 0.
\end{equation}
\end{lemma}

\begin{proof}
Suppose for contradiction that both $W(0) > 0$ and $[t^2]W > 0$. Let $k < z$ be the two active middle odd roots in the working layout; the three rows reading the lower even boundary lie at $m, c, d$ with $k < m < c < z < d$. Pick $\eta \in (c, d)$, first perform an arbitrarily small uniform homothetic widening of $\boxA_*$ (preserving all strict signs), and then replace the lower even boundary by shifting $W(t)$ by $\delta(t - k)(t - z)(t - \eta)$ below the common upper even boundary. Increasing $\delta > 0$ preserves the values at $k$ and $z$, preserves the signs at the four outer odd roots, raises the lower bound at $t = 0$, keeps all three lower-even readings inside the new interval, and leaves all four upper-even readings unchanged. Stopping at the first $\delta > 0$ where either $W(0)$ or $[t^2]W$ vanishes produces a Hurwitz box in which all seven rows of~\eqref{eq:seven-rows} remain realizable with the same positive weights, yet $\sigma$ strictly decreases---contradicting minimality of~\eqref{eq:score}.
\end{proof}

By Lemma~\ref{lem:width-face} and the odd-face reduction ($[t]V = 0$ on the direct last word), either $W(0) = 0$ (fixed constant term, excluded by the zero-constant six-width theorem in \path{LastWordZeroConstantExclusions}) or $W(0) > 0$ and $[t^2]W = 0$, so $W(\tau) = w_0 + w_1 \tau + w_3 \tau^3$ with $w_0 > 0$ and $w_1, w_3 \ge 0$. The affine case $w_3 = 0$ is excluded by the affine even-width lemma (\path{DirectLastAffineSmallReadout}).

For $w_3 > 0$, parametrize the five-lower-contact spectrum in hyperbolic Cayley coordinates $t(q) = q - 1/q$, $T_j(q) = (q - j)/(1 + j q)$, with complex residual root at $\zeta = 2\ii$, physical origin $o = t(h) = -A$ ($0 < h < 1$), three reference parameters $u_0, v_0, w_0^*$, negative even-width root $r \in (0, h)$, and residual quadratic $q^2 + \sigma q + \delta$ ($0 < \delta < 1$, $\sigma^2 < 4\delta$).

\begin{lemma}[Residual root product bound]\label{lem:product}
Every admissible five-lower-contact spectrum with $W(\tau) = w_0 + w_1\tau + w_3\tau^3$ ($w_0, w_3 > 0$) satisfies $r\delta < h^3$.
\end{lemma}

\begin{proof}
With $X = 1/r - r$, the five-spectrum reconstruction yields $(1 - \delta)\sigma = \delta(X - 3A)$ and
\[
  F(\delta) \coloneqq \frac{(1+\delta)^2}{\delta} - (X^2 - 3AX + 3A^2) - \frac{\delta(X - 3A)^2}{(1-\delta)^2} \ge 0,
\]
which is strictly decreasing on $\delta \in (0,1)$. If $d_* \coloneqq h^3/r \ge 1$, then $\delta < 1 \le d_*$. Otherwise $h^3 < r < h$. When $h^2 \le 2 - \sqrt{3}$, substituting $b = h^2$ and $r/h = (b + z)/(1 + z)$ ($z > 0$) expresses $F(d_*)$ as a positive multiple of $b^2(b-1)^3 + bCz + (1+b)Cz^2 + Cz^3$ with $C = (b-1)(b+1)(b^2-4b+1) \le 0$; since the constant term $b^2(b-1)^3$ is strictly negative, $F(d_*) < 0$ and hence $\delta < d_*$. When $h > \sqrt{2 - \sqrt{3}} > 31/60$, assuming $r\delta \ge h^3$ forces $h < 11/20$, $\sigma < 0$, and at the first square contact $q_s \in (1, v_0)$ yields $1 < q_s^2 T_{1/2}(q_s)|T_4(q_s)|$, equivalent to $t(q_s)^2 - \frac{9}{2}t(q_s) + 6 < 0$, which is impossible since its discriminant is $-15/4$.
\end{proof}

\begin{proposition}[Exclusion of the infinity-end configuration]\label{prop:direct-end}
No minimal-width first-loss box $\boxA_*$ can realize~\eqref{eq:seven-rows} with $j = 7$ and word $1123445$.
\end{proposition}

\begin{proof}[Proof outline]
By Lemma~\ref{lem:width-face}, the remaining case is $W(\tau) = w_0 + w_1\tau + w_3\tau^3$ with $w_0, w_3 > 0$. If the pole product satisfies $u_0 v_0 \ge 13/2$, the three lower-row prices yield a direct large-product contradiction (\path{DirectLastLargeProductExclusion}). For $u_0 v_0 < 13/2$, mapping the physical origin to infinity via $q \mapsto T_h(q)$ transforms the three residual roots into $\lambda_j = T_h(\lambda_j^0)$ with product $A_3 < 0$ (by Lemma~\ref{lem:product}), giving a positive strictly decreasing residual contribution $g(t)$ on the flat chart. Fixing $g(d)$ bounds both the location of $d$ and the gap $z - d$; splitting on $d \le u + v$ versus $d > u + v$ (where $u = T_h(u_0)$, $v = T_h(v_0)$) combines the early-root product and height payments into a single polynomial strictly positive on the closed parameter domain (\path{DirectEndPricePositive}, \path{DirectLastSmallProductExclusion}), contradicting the two upper-contact signs in~\eqref{eq:seven-rows}.
\end{proof}

\begin{proof}[Proof of Theorem~\ref{thm:main}]
If Theorem~\ref{thm:main} failed, there would exist a Hurwitz box $\boxA$ with $0 \in \hull(\boxA)$ by Lemma~\ref{lem:hull}. Choosing one minimizing~\eqref{eq:score}, Proposition~\ref{prop:first-loss} and Proposition~\ref{prop:classification} reduce its first-loss subbox $\boxA_*$ to either the zero-end configuration ($j = 0$, word $1223455$) or the infinity-end configuration ($j = 7$, word $1123445$). Propositions~\ref{prop:zero-end} and~\ref{prop:direct-end} rule out both. Hence $0 \notin \hull(\boxA)$ for every Hurwitz box $\boxA$, and Lemma~\ref{lem:hull} provides a common real SPR numerator of exact degree $7$ with $b_0, b_7 > 0$.
\end{proof}

\section*{Acknowledgements}
GPT-6 Astra was used for calculations, proof development, and editorial assistance. AI-generated suggestions were verified against the mathematical arguments and the accompanying formal proof; responsibility for the final manuscript rests with the authors. The standalone Lean~4 formalization of Theorem~\ref{thm:main} (\path{SPR.N7.robustSPR}) is available at \url{https://github.com/dgjszy/septic-spr-proof}.

\bibliographystyle{plain}
\bibliography{references}

\end{document}